\documentclass[11pt]{article}
\author{Bing-Long Chen, Ruo-Bin Wu\\[8pt]}
\title{\textbf{An improved characterization of the Kerr--Newman metric}}
\date{Dec. 23, 2026}
\usepackage{latexsym}
\usepackage{amsmath,amsthm}
\usepackage{amssymb,amscd}
\usepackage[mathscr]{eucal}
\usepackage{centernot,bm}
\newtheorem{theorem}{Theorem}[section]

\numberwithin{equation}{section}
\begin{document}
\maketitle
\begin{abstract}
    We classify the local geometry of stationary electrovacuum spacetimes when a pair of Wong-type tensors vanishes.  This extends  the classification result of Perj\'es \cite{P84} for stationary vacuum spacetimes with a vanishing Simon tensor to the electrovacuum setting.
    
    \end{abstract}
\section{Introduction}

A natural question in the study of the Einstein equations is whether the local spacetime geometry can be determined by geometric relations between the matter fields and the observers.  In a stationary spacetime, where observers are defined by a timelike Killing field,  the  question is more concrete. 

In the vacuum case, the Kerr spacetime is  the best-known  solution describing a rotating black hole,     which is believed to be the only black hole solution of the stationary vacuum Einstein equations. It is therefore important to  characterize the  Kerr geometry. In 1984,  Simon \cite{S84} introduced a  three-index tensor, now known as the Simon tensor, which is a complex generalization of the Cotton–York tensor, and showed that the tensor vanishes on the Kerr spacetime. In 1999,  Mars \cite{M99} developed a spacetime formulation of this characterization,    clarifying  the  relation to the alignment of the Killing two-form with the Weyl curvature. In particular, in a stationary, asymptotically flat vacuum spacetime, if the Mars--Simon tensor vanishes on a connected region containing asymptotic infinity, then that region is locally isometric to the Kerr spacetime.    

 An electrovacuum spacetime is a four-dimensional Lorentzian manifold $(\mathcal{M},\tilde{g})$ endowed with a real 2-form $\tilde{H}$ such that the Einstein--Maxwell equations 
\begin{equation}
\begin{split}
&\tilde{R}_{\alpha\beta}-\frac{1}{2}\tilde{R}\tilde{g}_{\alpha\beta}=2\tilde{H}_{\alpha}{}^{\sigma}\tilde{H}_{\beta\sigma}-\frac{1}{2}\tilde{g}_{\alpha\beta}\tilde{H}_{\mu\nu}\tilde{H}^{\mu\nu},  \\
&\tilde{D}^{\alpha}\tilde{H}_{\alpha\beta}=0,\ \tilde{D}_{[\alpha}\tilde{H}_{\beta\gamma]}=0
\end{split}
\end{equation}
hold, where   $\tilde{D}$ denotes  the Levi-Civita connection of $\tilde{g}$.  If $(\mathcal{M},\tilde{g})$ admits  a Killing vector field $X$ such that $\mathcal{L}_{X}\tilde{H}=0$, we say $(\mathcal{M},\tilde{g},\tilde{H}, X)$ is a stationary electrovacuum spacetime.  The Kerr--Newman solution is a classical exact solution to the Einstein--Maxwell equations. It describes a charged, rotating, stationary black hole spacetime. It is axisymmetric and asymptotically flat, and is characterized by three parameters: the mass $M$, the angular momentum $J=Ma$ and the electric charge $Q$. When  $Q=0$,  it reduces to the Kerr solution.   Although black-hole uniqueness  has not yet been established in full generality, Kerr--Newman solutions are generally believed, under standard assumptions, to describe the final states of all charged stationary black-holes.  Therefore, the characterization of the Kerr--Newman solutions has become an important problem.

In 2009, Wong \cite{W09} generalized  the characterization results in \cite{S84} and \cite{M99} to the electrovacuum case by characterizing the relevant geometries through the vanishing of a pair of tensors $(\mathcal{B}, \mathcal{Q})$. 
The Killing 2-form of $X$ and its complex self-dual combination are defined by $\tilde{F}_{\alpha\beta}\triangleq\tilde{D}_{\alpha}X_{\beta},\ \mathcal{F}_{\alpha\beta}\triangleq\tilde{F}_{\alpha\beta}+i \ast \tilde{F}_{\alpha\beta}$, where $\ast \mathcal{\tilde{F}}$ is the Hodge dual of $\tilde{F}$.  Wong's tensors $\mathcal{B}$ and $\mathcal{Q}$ are defined by
\begin{equation}
\begin{split}
       \mathcal{B}_{\alpha\beta}& \triangleq \mathcal{F}_{\alpha\beta}+ f_1 \mathcal{H}_{\alpha\beta},\\
\mathcal{Q}_{\alpha\beta\gamma\delta}&\triangleq\mathcal{W}_{\alpha\beta\gamma\delta}+f_2 (\mathcal{F}\tilde{\otimes}\mathcal{H})_{\alpha\beta\gamma\delta}.
\end{split}
\end{equation}
Here,   $\mathcal{W}=W+i \ast W$, $\mathcal{H}=\tilde{H}+i \ast \tilde{H}$  are  the self-dual complexifications  of the Weyl curvature tensor $W$ and  the electromagnetic 2-form $\tilde{H}$. The functions  $f_1$ and $f_2$ are suitably defined  on the asymptotically flat spacetime, and $\mathcal{F}\tilde{\otimes}\mathcal{H}$ denotes the symmetric spinor product of  $\mathcal{F}$ and $\mathcal{H}$. Wong \cite{W09} showed that in an asymptotically flat electrovacuum spacetime, the vanishing of $\mathcal{B}$ and $\mathcal{Q}$  implies that the spacetime is locally isometric to the Kerr--Newman spacetime.

It should be noted that without the assumption of asymptotic flatness,  even if the Simon tensor vanishes, we cannot conclude that the spacetime is locally isometric to the Kerr spacetime. Nevertheless,  the  remarkable result of   Perj\'es \cite{P84} shows that  the algebraic relation between the Killing two-form and the Weyl curvature allows us to reduce and integrate the vacuum Einstein equations directly, and completely  classify all  vacuum spacetimes with a vanishing Simon tensor. In this paper, we employ the same strategy to extend  the result of  Perj\'es \cite{P84} to the electrovacuum setting. Since these results are important in applications and have not yet appeared in the literature, we believe that presenting them here is worthwhile. 

We first introduce some Wong-type tensors on electrovacuum  spacetimes which are not necessarily asymptotically flat. 

 Notice that the vanishing of Wong's tensors implies the following two properties:

1) the complexified Killing 2-form $\mathcal{F}$ is proportional to the complexified electromagnetic 2-form $\mathcal{H}$;

2) the principal null directions of the complexified  Weyl tensor $\mathcal{W}$ coincide with the principal null directions of the complexified Killing 2-form $\mathcal{F}$.

Clearly,  1) is equivalent to the statement that $i_{X}\mathcal{F}$ is proportional to $i_{X}\mathcal{H}$, where $i_{X} \mathcal{F}$  (or  $i_{X} \mathcal{H}$) is the contraction of $X$ with $\mathcal{F}$ (or $\mathcal{H}$). This is equivalent to the vanishing of the 2-form $i_{X}\mathcal{F}\wedge i_{X}\mathcal{H}$. 

Condition 2) is equivalent to the vanishing of the spacetime Mars--Simon tensor introduced by Mars \cite{M99}.

Let the Killing field $X$ be timelike, and let $u^2=-\tilde{g}(X,X)>0$.
Let  $\xi_\mu:=2\mathcal F_{\alpha\mu}X ^\alpha,  \eta_{\alpha} =u^{-1}\mathcal{H}_{\alpha\beta}X^{\beta}$ be two  complex 1-forms.    Then  1) and 2)  are jointly equivalent to the simultaneous vanishing of the following two tensors:  
\begin{equation}\label{1.3}
\begin{split}
\tilde{S}_{\alpha\beta}&\triangleq\frac{1}{2u^{5}}\tilde{\epsilon}_{\gamma\rho\delta(\alpha} \mathcal{W}_{\beta)\mu}{}^{\delta}{}_{\nu}\xi^{\gamma}X^{\rho}X^{\mu}X^{\nu},    \\
   \tilde{W}_{\alpha\beta}&\triangleq\xi_{\alpha}\eta_{\beta}-\xi_{\beta}\eta_{\alpha}.
\end{split}
\end{equation}

\begin{theorem}\label{t1.1}
    Let $(\mathcal{M},\tilde{g},X, \tilde{H})$ be a stationary electrovacuum spacetime with a timelike Killing field  $X$ and an electromagnetic field $\tilde{H}$.  Suppose  that $\tilde{S}_{\alpha\beta}=0, \tilde{W}_{\alpha\beta}=0$ on a connected region $U \subset \mathcal{M}$. Then  on $U$, the spacetime is locally isometric to a member of one of the following classes:
\begin{enumerate}
        \item[$ a)$]  Minkowski spacetime,
    \item[$ b)$]    the generalized charged Taub--NUT family,

    \item[$ c)$]  stationary electrovacuum pp-waves,

    \item[$ d)$] non-accelerating Carter-type electrovacuum solutions,

    \item[$e)$] the Bertotti–Robinson spacetime.
\end{enumerate}
\end{theorem}

Conversely, if the stationary Killing field is timelike, then every spacetime locally isometric to a member of one of the classes a)-e) satisfies  $\tilde{S}_{\alpha\beta}=0 $ and $ \tilde{W}_{\alpha\beta}=0$.

The classification above is roughly obtained by distinguishing five cases according to whether $\xi,\ \xi\wedge\bar{\xi}$, and $\tilde{g}(\xi,\xi)$ vanish. Since these conditions depend on the choice of the timelike Killing field $X$, the same spacetime may arise in different cases.  In the classification, we also take into account whether the spacetime Weyl curvature $W$ vanishes.    In Case a),  $\xi=0$.  In Case b), $\xi\wedge \bar{\xi}=0$ and ${W}\neq 0$.  In Case c), $\tilde{g}(\xi,\xi)=0$. In Case d), we have $\xi\wedge \bar{\xi}\not \equiv 0$, $\tilde{g}(\xi,\xi)\not \equiv 0$.  In  Cases a) and e), we have   $W\equiv0$.

We should mention that   Bini, Cherubini, Jantzen, and Miniutti \cite{B04} have investigated the properties of the Mars--Simon tensor  $\tilde{S}$  on  stationary electrovacuum spacetimes.   They  observed that  1) and 2) hold  on the Kerr--Newman--Taub--NUT spacetimes.  In the above classification theorem,  Kerr--Newman--Taub--NUT spacetimes belong to Case $ d)$.

 We would also like to mention the closely related work of Nozawa \cite{N21}, who introduced some obstruction tensors $\mathcal{N}, N^1,N^2$ and derived the Kerr--Newman--NUT family from their vanishing when  $d\mathcal{E}\wedge d\bar{\mathcal{E}}\neq 0$, where $\mathcal{E}$ is the Ernst potential. The Kerr--Newman--NUT family belongs to class d) in Theorem \ref{t1.1}.  The vanishing of  $\mathcal{N}$ is equivalent to  $\tilde{W}=0$ in (\ref{1.3}).   The vanishing of  tensors $N^1$ and $N^2$ is equivalent to   $\mathcal W(\cdot,X,\cdot,X)=G(\mathcal{E},\Phi)(\xi\otimes\xi)^{TF}$, where $G$ is an explicit  function of the Ernst potential $\mathcal{E}$ and the electromagnetic potential $\Phi$. Here  $(\xi\otimes\xi)^{TF}$ is the trace-free part of $\xi\otimes \xi$. 

\paragraph{AI Disclosure} An  AI tool  was used  to assist in checking the proof.   Case e) in Theorem \ref{t1.1} was identified with the assistance of AI.   It is an  extremal case of classes b) and d);  more precisely,  it  corresponds to the zero integration constant of (\ref{3.18})  and to  the trivial constant  solution of  (\ref{6.9}).

\paragraph{Acknowledgments} We thank M. Nozawa for  drawing our attention to his work \cite{N21} and its  connection with   ours. This work is partially supported by the National Key R$\&$D Program of China (No. 2022YFA1005400) and NSFC grant 12141106.

\section{The Mars--Simon tensor}
In a stationary electrovacuum spacetime, we consider a region in which $X$ is timelike. One can choose local coordinates $(t,x^i)$  adapted to $X$ such that $X=\frac{\partial}{\partial t}$. The coordinate $t$ is then an affine parameter of the integral curves of $X$. In these coordinates, the metric $\tilde{g}$ takes the form
\begin{equation}\label{2.1}
\tilde{g}=-u^2(dt+\omega_{i}dx^{i})^{2}+\tilde{h}_{ij}dx^{i}dx^{j}.    
\end{equation}

 Since $X$ is a Killing vector field,  we have 
  \begin{equation}\label{2.2}
 \begin{split}
  \tilde{D}_{[\mu}\tilde{F}_{\alpha\beta]}& =0,\\
  \tilde{D}_{\mu}\tilde{F}_{\alpha\beta}& =\tilde{R}_{\alpha\beta\nu\mu}X^{\nu}.    
\end{split}
\end{equation}

Since  $\mathcal{L}_{X}\tilde{S}=0$, the tensor  $\tilde{S}$ can be locally reduced to the Killing trajectories.  It is more convenient to express $\tilde{S}$ in terms of the conformal metric $h=u^2\tilde{h}$ rather than $\tilde{h}$. Let $\nabla$ and $\epsilon=\{\epsilon_{ijk}\}$ be the covariant derivative and volume form of $h$, respectively. Define the complex 1-form $G\triangleq\frac{1}{2u^2}\xi=a-\frac{iu^2}{2}curl(\omega)$,  where $curl(\omega)_i=\epsilon_{i}{}^{jk}\nabla_j\omega_k,\ a_i=\nabla_i \log u$. 

We compute the Simon tensor directly (cf. \cite{B04}),
\begin{equation}\label{2.3}
    \begin{split}
        \tilde{S}_{ij}=&-\frac{u}{4}\epsilon_{kli}G_k(\nabla_jG_l+\nabla_lG_j)-\frac{u}{4}\epsilon_{klj}G_k(\nabla_iG_l+\nabla_lG_i)\\
        &-\frac{u}{4}\epsilon_{kli}G_jG_k\bar{G}_l-\frac{u}{4}\epsilon_{klj}G_iG_k\bar{G}_l-\frac{u}{4}\epsilon_{kli}G_k\tilde{R}_{lj}-\frac{u}{4}\epsilon_{klj}G_k\tilde{R}_{li}\\
        \triangleq &-uS_{ij}.
    \end{split}
\end{equation}

Using (\ref{2.2}), we obtain the following identities by direct computation (see \S 18 of \cite{HKM03} for details): 
\begin{equation}\label{2.4}
    \nabla_iG_i=\langle G,  G\rangle_{h}-\langle \bar{G},  G\rangle_{h}+\langle \eta,  \bar{\eta}\rangle_{h},
\end{equation}
\begin{equation}\label{2.5}
  \nabla_iG_j-\nabla_jG_i =-\eta_i\bar{\eta}_j+\eta_j\bar{\eta}_i+ G_i\bar{G}_j-\bar{G}_iG_j,\\
   \end{equation}
\begin{equation}\label{2.6}
\begin{split}
      R_{ij}&=(4u^4)^{-1}(\xi_i\bar{\xi}_j+\xi_j\bar{\xi}_i)-u^{-4}(h_{ij}\tilde{R}_{XX}-h_{ik}h_{jl}\tilde{R}^{kl})\\
      &=    G_i\bar{G}_j+G_j\bar{G}_i-\eta_i\bar{\eta}_j-\bar{\eta}_i\eta_j.
\end{split}
\end{equation}
Equation (\ref{2.5}) can be rewritten as  $curl G=G\times\bar{G}-\eta\times\bar{\eta}$.

The Maxwell equations can be written as
\begin{equation}\label{2.7}
   div_h(u \eta)=2\langle G,  u\eta\rangle_h,\ \ d(u \eta)=0.
\end{equation}

We  choose a complex tetrad $\{e_0=l,e_+=m,e_-=\bar{m}\}$  on a constant-$t$ slice such that $h(l,l)\triangleq h_{00}=1,\ h(m,m)\triangleq h_{++}=0,\ h(\bar{m},\bar{m})\triangleq h_{--}=0,\ h(m,\bar{m})\triangleq h_{+-}=1$. 

Moreover, by choosing $l$ to be the projection of the principal null direction of $\mathcal{F}$ and applying a rotation, we may assume that
\begin{equation}
    G_{+}\triangleq G(m)=0,\ \ \langle \nabla_{l}m,\bar{m}\rangle =0,    
\end{equation}
which also implies $\eta_+\triangleq \eta(m)=0$ if $\tilde{W}_{\alpha\beta}=0$. 

Following the computations in \cite{P84}, the connection coefficients of $h$ can be  given by 
\begin{equation}
    \begin{aligned}
    \nabla_{l}l&=-\kappa \bar{m}-\bar{\kappa}m,\nabla_{l}m=\kappa l,\nabla_{l}\bar{m}=\bar{\kappa}l;\\
    \nabla_{m}l&=-\sigma\bar{m}-\bar{\rho}m,\nabla_{m}m=\sigma l-\bar{\tau}m,\nabla_{m}\bar{m}=\bar{\rho} l+\bar{\tau}\bar{m};\\
    \nabla_{\bar{m}}l&=-\bar{\sigma}m-\rho\bar{m},\nabla_{\bar{m}}\bar{m}=\bar{\sigma} l-\tau \bar{m},\nabla_{\bar{m}}m=\rho l+\tau m.
    \end{aligned}
\end{equation}

The components of $S$ are given by
\begin{equation}\label{2.10}
   \begin{split}
       S_{00}\triangleq& S(l,l)=-i\kappa G_0G_-,\\
       S_{0+}\triangleq& S(l,m)=-\frac{i}{2}\sigma G_0G_-+\frac{i}{2}\kappa G_0^2,\\
       S_{0-}\triangleq& S(l,\bar{m})=\frac{i}{2}G_0DG_- - \frac{3i}{2} \rho G_0 G_- - \frac{i}{2} \bar{\kappa} G_{0}^2-\frac{i}{2}G_0^2G_-
+\frac{i}{2}G_0\bar{G}_0G_-\\
&\qquad \qquad \ - \frac{i}{2}G_0\eta_-\bar{\eta}_0,
   \end{split} 
\end{equation}
\begin{equation}\label{2.11}
\begin{split}
    S_{++}\triangleq& S(m,m)= i\sigma G_0^2,\\
    S_{+-}\triangleq& S(m,\bar{m})= \frac{i}{2}\kappa G_0G_-,\\
    S_{--}\triangleq& S(\bar{m},\bar{m})=iG_0\bar{\delta}G_--i\bar{\sigma}G_0^2+i\tau G_0G_--iG_-\bar{\delta}G_0-i\rho G_-^2,
\end{split}    
\end{equation}
where $D\triangleq \partial_l,\ \delta\triangleq \partial_m,\ \bar\delta\triangleq \partial_{\bar{m}}.$

We conclude this section by expressing the differential equations for  $G$ in the  tetrad $\{l, m,\bar{m}\}$: 
\begin{equation}\label{2.12}
    \begin{split}
        DG_0=&-\kappa G_-+2\rho G_0+G_0G_0-G_0\bar{G}_0+\eta_0\bar{\eta}_0,\\
        \delta G_0=&-\kappa G_0-\sigma G_--G_0\bar{G}_++\eta_0\bar{\eta}_+,\\
        \delta G_-=& (\bar{\rho}-\rho)G_0+\bar{\tau}G_--G_-\bar{G}_++\eta_-\bar{\eta}_+,\\
        \bar{\delta}G_0-D&G_-+\rho G_-+\bar{\kappa}G_0-G_-\bar{G}_0+\eta_-\bar{\eta}_0=0.
    \end{split}
\end{equation}

\section{Degenerate solutions}

In the subsequent sections, we assume $\tilde{S}=0$ and $\tilde{W}=0$. 

Note that for any two horizontal 1-forms $A=A_idx^i$, $B=B_idx^i$, one can naturally define a horizontal 1-form $A\times B=\epsilon_{ijk}A^jB^kdx^i=\pm i_{u^{-1}X} \ast (A\wedge B)$. 

In this section, we  deal with the degenerate solutions, namely, solutions for which $G\times \bar{G}=0$ and $G\neq 0$ hold everywhere. 

Since we already have $G_{+}=0$, $G\times \bar{G}=0$  implies     $G_-=0$.  The only non-vanishing component of $G$ is $G_0$.

Substituting $G_{+}=G_{-}=0$ into Equations (\ref{2.10})-(\ref{2.12}),  we obtain 
\begin{equation} \label{3.1}
    \kappa=\sigma=0,\ \ \rho=\bar{\rho},\ \ \ \delta G_0=\bar{\delta}G_0=0.
\end{equation}
We find that the only possible non-vanishing component of the spacetime Weyl curvature tensor is
\begin{equation}
    \Psi_2=u^2(\rho+G_0)G_0.
\end{equation}
This is the same structure  as in the vacuum case, and the spacetime is of Petrov type D or type O.

Since $\nabla_l l=0$  $(\kappa=0)$, $l$ is a geodesic vector field.  Let $r$ be the affine parameter of the integral curves of $l$.  Then $h$ can be written as a warped product metric of the form
\begin{equation}\label{3.3}
    h=dr^2+\gamma_{AB}(r,\theta)d\theta^Ad\theta^B.
\end{equation}
Let $K_{AB}=\frac{1}{2}\partial_r \gamma_{AB}$ denote the second fundamental form of the level sets $\{r=const\}.$ Using $\sigma=0$, we have 
\begin{equation}
 K_{++}=-\sigma=0.
\end{equation}
Hence
\begin{equation}
    K_{AB}=\frac{H(r,\theta)}{2}\gamma_{AB},\rho=-\frac{H}{2}.
\end{equation}
Combining (\ref{2.6}) and the Codazzi equation, we have  
\begin{equation}
   0= R_{rA}=\centernot{\nabla}\!\!_B K_{AB}-\centernot{\nabla}\!\!_A K_{BB}=-\frac{1}{2}\partial_A H=0.
\end{equation}
Thus $H$ depends only on $r$. Now $h$ takes the form
\begin{equation} \label{3.7}
      h=dr^2+\Omega^2(r)q_{AB}(\theta)d\theta^Ad\theta^B.
\end{equation}
Moreover, (\ref{2.6}) yields
\begin{equation}\nonumber
   0= R_{AB}(g)=\centernot{R}\!\!_{AB}(q)-[\Omega\Omega''+(\Omega')^2]q_{AB}.
\end{equation}

This implies  $q_{AB}(\theta)d\theta^Ad\theta^B$ has constant sectional curvature, say $k$, and  $\Omega\Omega''+(\Omega')^2$ is constant. By identifying the constant, we find  $(\Omega^2)''=2k$, which gives 

\begin{equation}
    \Omega^2=kr^2+2c_1r+c_2,  
\end{equation}
for some constants $c_1,c_2$. 
Setting $\chi=\frac{R_{00}}{2}$ and using (\ref{3.7}),  we obtain
\begin{equation}\label{3.9}
 \chi=-\frac{\Omega''}{\Omega}=\frac{c_1^2-kc_2}{\Omega^4}=G_0\bar{G}_0-\eta_0\bar{\eta}_0\end{equation}
 where the last equality follows from (\ref{2.6}). 
 
Let $y=\frac{\Omega}{u}$ be the areal radius.  Let   $G=a-\frac{iu^2}{2}curl\omega=G_0(r)dr$, where $G_0$ is a function of $r$ alone (see (\ref{3.1})).  Since $d\log u=Re(G_0(r))dr$, we infer that $u$ depends only on $r$. Then
\begin{equation}
    d\omega=-\frac{2ImG_0}{u^2}curl(r)=-\frac{2ImG_0}{u^2}\Omega^2 vol_q=-2Im(G_0)y^2(r)vol_q.
\end{equation}
Since $Im (G_0) y^2$ is a function of $r$ alone and $d^2\omega=0$,  it follows that  $n=Im(G_0) y^2 $ is a constant.  Hence
\begin{equation}\label{3.11}
    d\omega=-2nvol_{q},\ G_0=\frac{u'}{u}+i \frac{n}{y^2}.
\end{equation}
Equation (\ref{3.11}) yields
\begin{equation}
    d\omega= -2nS_kd\theta\wedge d\phi,
\end{equation}
where 
\begin{equation}
\begin{aligned}S_k &=
\begin{cases}
\frac{\sin\sqrt{k}\theta}{\sqrt{k}}, & k>0,\\
\theta, & k=0,\\
\frac{\sinh \sqrt{-k}\theta}{\sqrt{-k}}, & k<0.
\end{cases}
\end{aligned}
\end{equation}
Hence $\omega=2n C_kd\phi+df$  for some real-valued function $f=f(r,\theta,\phi)$, and 
\begin{equation} \label{3.14}
\begin{aligned}
C_k =
\begin{cases}
\frac{\cos\sqrt{k} \theta}{k}, & k>0,\\
1-\frac{1}{2}\theta^2, & k=0,\\
\frac{\cosh\sqrt{-k}\theta}{k}, & k<0.
\end{cases}
\end{aligned}
\end{equation}

Taking the real part of  the first  equation of  (\ref{2.12}), 
\begin{equation}\label{3.15}
    (Re (G_0))^{\prime}=2\rho Re (G_0)+Re(G_0G_0-G_0\bar{G}_0+\eta_0\bar{\eta}_0),
\end{equation}
and combining (\ref{3.15}) with (\ref{3.9}) and $\rho=-\frac{\Omega'}{\Omega}$, we find   
\begin{equation}
    \begin{split}
        (\log y)''&=(\log\Omega)''-\{-2(\log\Omega)'(\log u)'+[(\log u)']^2-\frac{n^2}{y^4}+\frac{ \Omega'' }{\Omega}\}\\
        &=-[(\log y)']^2+\frac{n^2}{y^4}, 
    \end{split}
\end{equation}
which is equivalent to 
\begin{equation}\label{3.17}
    y''=\frac{n^2}{y^3}.
\end{equation}
Multiplying (\ref{3.17}) by $y^{\prime}$ and integrating with respect to $r$, we obtain 
\begin{equation} \label{3.18}
(y^{\prime})^2=C_1-\frac{n^2}{y^2}
\end{equation}
for some nonnegative constant $C_1$. We distinguish two cases.

\textbf{(DI)}. $C_1>0$.

Multiplying both sides of (\ref{3.17}) by $y^2$, we find  
\begin{equation}\label{3.19}
(y^2)''=2yy''+2(y')^2=2C_1.
\end{equation}

Integrating (\ref{3.19}) yields 
\begin{equation}
C_1y^2=(C_1r+C_2)^2+n^2.
\end{equation}

If we perform a coordinate transformation $\tilde{t}=\frac{t}{\sqrt{C_1}}$, $\tilde{r}=\sqrt{C_1}r+\frac{C_2}{\sqrt{C_1}}$, we find $\tilde{\Omega}^2=C_1\Omega^2$, $\tilde{y}^2=y^2$, $\tilde{n}=\frac{n}{\sqrt{C_1}}$ (this is equivalent to considering the new vector field $\sqrt{C_1}X$).  Then  $\tilde{y}^2=\tilde{r}^2+\tilde{n}^2$.  After performing this transformation, we drop the tildes for notational simplicity. The  equation then becomes
\begin{equation}
y^2=r^2+n^2.    
\end{equation}

Finally, the Maxwell equations reduce to
\begin{equation}
    \begin{split}
        div_h(u\eta)&=\frac{1}{\Omega^2\sqrt{\det q}}(\Omega^2\sqrt{\det q}u\eta_0)'\\
                    &=(u\eta_0)'+2(\log\Omega)'u\eta_0\\
                    &=2(\log u)'u\eta_0+2iu\eta_0\frac{n}{y^2},
    \end{split}
\end{equation}
which implies
\begin{equation} \label{3.23}
    (y^2u\eta_0)'=2inu\eta_0.
\end{equation}
Solving (\ref{3.23}) gives 
\begin{equation} \label{3.24}
    u\eta_0=\frac{q_e-iq_m}{(r+in)^2}.
\end{equation}
Let $Q^2=q_e^2+q_m^2$ denote the square of the total electromagnetic charge.

 Substituting (\ref{3.24}) into (\ref{3.9}) yields 
\begin{equation}
    \frac{k}{\Omega^2}+\frac{1}{y^2}-\frac{2(kr+c_1)r+Q^2}{\Omega^2y^2}=0.
\end{equation}
Hence
\begin{equation}
    kn^2+c_2-Q^2=0.
\end{equation}

Recall that $\omega=2nC_kd\phi+df$. Let $c_1=-m,\Delta=\Omega^2,\Sigma=y^2, \tilde{t}=t+f$. Then we have 
\begin{equation} \label{3.27}
    \tilde{g}=-\frac{\Delta}{\Sigma}(d\tilde{t}+2nC_kd\phi)^2+\frac{\Sigma}{\Delta}dr^2+\Sigma(d\theta^2+S_k^2d\phi^2),
\end{equation}
where
\begin{equation}
    \Delta=kr^2-2mr+Q^2-kn^2,\  \Sigma=r^2+n^2.
\end{equation}

When $Q=0, $  (\ref{3.27}) recovers the vacuum classification in \cite{P84}.

\textbf{(DII)}. $C_1=0$.

When $C_1=0$, we have $n=0$ and $y'= 0$. Since $y=\frac{\Omega}{u}>0$, $y=y_0$ for some positive constant $y_0$. Equation (\ref{3.23}) reduces to $(y^2u\eta_0)'=0$, which implies 
\begin{equation}\label{3.29}
u\eta_0=\frac{q_e-iq_m}{y_0^2}.     
\end{equation}
Moreover, since $G_0=(\log u)'=(\log \Omega)'=-\rho $, we have $\Psi_2=0$, which implies $W=0$.  Equation (\ref{3.15}) becomes
\begin{equation}\label{3.30}
    \frac{Q^2}{u^2y_0^4}=(\log\Omega)''+2[(\log\Omega)']^2=\frac{k}{\Omega^2}.
\end{equation}
If $Q=0$, then $k=0$ and the spacetime is flat. 

Assume that $Q\neq 0$.  Then (\ref{3.30}) yields $y_0^2=\frac{Q^2}{k},\ k>0$. The metric takes the form
\begin{equation}
    \tilde{g}=-\frac{k\Omega^2}{Q^2}dt^2+\frac{Q^2}{k\Omega^2}dr^2+\frac{Q^2}{k}(d\theta^2+S_k^2d\phi^2).
\end{equation}
Let $\tilde{t}=\frac{t}{k},\ \tilde{r}=kr+c_1,\ \tilde{\theta}=\sqrt{k}\theta,\ \tilde{\phi}=\phi$. Then
\begin{equation}\label{3.32}
    \tilde{g}=-\frac{k^2}{Q^2}(\tilde{r}^2+kc_2-c_1^2)d\tilde{t}^2+\frac{Q^2}{k^2(\tilde{r}^2+kc_2-c_1^2)}d\tilde{r}^2+\frac{Q^2}{k^2}(d\tilde\theta^2+\sin^2\tilde{\theta}d\tilde\phi^2).
\end{equation}
This is the Bertotti–Robinson spacetime.
\section{Null solutions}

In this section, we  deal with the null  solutions, namely, solutions for which $G \cdot {G}=0$ and $G\neq 0$ hold everywhere.

If $G\cdot G=0,$ then $G_0=0$. As in the preceding case,  substituting $G_0=0$, $G_{+}=0$  into Equations (\ref{2.10})-(\ref{2.12})  yields
\begin{equation} \label{4.1}
   \rho=0,\sigma=0,\kappa=0.
\end{equation}
Combining this with $\nabla_{l}l=0$,   we may choose $l=\partial_r$. Note that (\ref{4.1}) implies that the second fundamental form of $\{r=const\}$ equals zero, i.e., $\partial_{r} \gamma_{AB}=0$ in (\ref{3.3}). Therefore, one can choose an isothermal complex coordinate $z$, and the metric $h$ takes the following form
\begin{equation}\label{4.2}
    h=dr^2+e^{2\lambda(z,\bar{z})}dzd\bar{z}.
\end{equation}
If $G=A dz+B d\bar{z}$,  $G\cdot G=0$ implies $AB =0$. Since $G\neq 0$,  we may assume $B\equiv 0$ and $G= A dz$.  The identity $G+\bar{G}=2a$ gives $G=2\frac{u_z}{u}dz.$ Since $\eta \wedge G=0$ and $u\eta=d\Phi$ for some electromagnetic potential  $\Phi$, we obtain $\Phi_{\bar{z}}=0$ and 
\begin{equation}
    \eta=\frac{\Phi_z}{u}dz.
\end{equation}
 Comparing both sides of (\ref{2.5}) gives
\begin{equation}
    (u^2)_{z\bar{z}}=|\Phi_z|^2=(|\Phi|^2)_{z\bar{z}}.
\end{equation}
Therefore
\begin{equation}
    u^2=|\Phi|^2+H(z)+\overline{H(z)},
\end{equation}
for some holomorphic   function $H(z)$.

Now in (\ref{2.6}), the only nonzero component of the Ricci curvature is $R_{z\bar{z}}$. Computing $R_{z\bar{z}}$ for the metric (\ref{4.2}), we have
\begin{equation}
    \partial_z\partial_{\bar{z}}(2\lambda-2\log u)=0,
\end{equation}
which yields
\begin{equation}
    e^{2\lambda}=u^2 e^{\tilde{H}+\overline{\tilde{H}}},
\end{equation}
where $\tilde{H}$ is a holomorphic function of $z$.  
Let  $w=\int e^{\tilde{H}}dz$. Then 
\begin{equation} \label{4.8}
    h=dr^2+u^2dwd\bar{w}.
\end{equation}
Combining this with $ImG=-\frac{u^2}{2} curl\omega$, we obtain 
\begin{equation} \label{4.9}
    d\omega=\frac{du^2}{u^4}\wedge dr, 
\end{equation}
and hence $\omega= -\frac{dr}{u^2}+df$ for some real-valued function $f=f(r,w,\bar{w})$. Substituting (\ref{4.8}) and (\ref{4.9}) into (\ref{2.1}), and applying the local coordinate transformation $\tilde{t}=t+f$, we obtain 
\begin{equation}\label{4.10}
    \tilde{g}=-u^2d\tilde{t}^2+2d\tilde{t}dr+dwd\bar{w}=-[|\Phi|^2+H+\bar{H}]d\tilde{t}^2+2d\tilde{t}dr+dwd\bar{w},
\end{equation}
which is an electrovacuum pp-wave.

\section{Characteristic coordinates}

In  Sections 5 and 6, we deal with the  case in which $G\neq 0$, $G\times \bar{G} \neq 0$  hold  everywhere and  $G\cdot G\not \equiv0$.

In this section, we choose characteristic coordinates to formulate the equations and perform some preliminary computations.  

Let $L_i=i\epsilon_{ijk}G^j\bar{G}^k\neq 0$.  Then $L=L_idx^i$ is real and  $\{L,G,\bar{G}\}$ forms a basis of the cotangent bundle of $\{t=const\}$.

Contracting $S$ with $G$, we have
\begin{equation}
    \begin{split}
        0=S_{ij}G^j=&\frac{1}{4}\epsilon_{kli}G^kG^j(\nabla_jG^l+\nabla^lG_j+G_j\bar{G}^l+\tilde{R}_{j}{}^{l})\\\\
        =&\frac{1}{2}\epsilon_{kli}G^k[\frac{1}{2}\nabla^l(G_jG^j)+\bar{G}^lG_jG^j-\bar{\eta}^l\eta_jG^j].
    \end{split}
\end{equation}
A further contraction with $\bar{G}$ gives
\begin{equation}\label{5.2}
    L(G\cdot G)=0.
\end{equation}
Similarly, contracting $S$ with $\bar{G}\otimes\bar{G}$ and using (\ref{2.5}), we obtain
\begin{equation}
    L^l\bar{G}^j\nabla_lG_j= L^l\bar{G}^j\nabla_jG_l=0,
\end{equation}
which implies
\begin{equation}\label{5.4}
    \begin{split}
            L(G\cdot\bar{G})&=0,\\
                \epsilon^{ijk}\nabla_{i}L_jL_k&=0.
    \end{split}
\end{equation}
Since $L\wedge dL=0$, by the Frobenius theorem, we have 
\begin{equation}\nonumber
    L=\chi \nabla\varphi(x),
\end{equation}
where $\chi$ and $\varphi$ are  real functions.

By analogy with the construction of Ernst coordinates, one can use the gravitational part
of the Ernst potential to construct coordinates.  In particular, $u\eta=d\Phi$ allows us to choose the complex  coordinate system 
\begin{equation}
    x^1=\mathcal{E},\ x^2=\bar{\mathcal{E}},\  x^3=\varphi,
\end{equation}
where $d\mathcal{E}=2u^2G-2\bar{\Phi}d\Phi$.

Since $\eta \wedge \xi=0$, we have  $d\Phi=\Phi_1d\mathcal{E}$, where $\Phi_1=\frac{\partial\Phi}{\partial\mathcal{E}}$, and $\frac{\partial\Phi}{\partial\overline{\mathcal{E}}}=
\frac{\partial\Phi}{\partial \varphi}=0$.  Similarly, we have $G=G_1 d\mathcal{E}=\frac{\partial_1u^2}{u^2}d\mathcal{E}$. From $d\log u=Re (G)$, we infer that $u$ is independent of $\varphi$. 

From  $\partial_1u^2=\frac{1}{2}+\Phi_1\bar{\Phi}$,  we have $u^2=\frac{\mathcal{E}}{2}+\Phi\bar{\Phi}+f(\bar{\mathcal{E}})$. Combining this with $\partial_2u^2=\frac{1}{2}+\overline{\Phi_1}{\Phi}$, we obtain $f^{\prime}(\bar{\mathcal{E}})=\frac{1}{2}$, which implies $f(\bar{\mathcal{E}})=\frac{1}{2}\overline{\mathcal{E}}+\text{const.}$  Hence   \begin{equation} \label{5.6} u^2=\frac{1}{2}(\mathcal{E}+\bar{\mathcal{E}})+|\Phi|^2+c_0, \end{equation} for some $c_0\in \mathbb{R}$.

With respect to the complex frame introduced above, the matrix of the metric  $h=(h_{ij})$ satisfies  
\begin{equation}\label{5.7}
    h^{-1}=\begin{pmatrix}
         \alpha &\beta &0 \\
         \beta& \bar{\alpha} &0\\
         0&0&\rho^{-2}
    \end{pmatrix},
     h=\begin{pmatrix}
         \frac{\bar{\alpha}}{D} &-\frac{\beta}{D} &0 \\
         -\frac{\beta}{D}&  \frac{\alpha}{D} &0\\
         0&0&\rho^{2}
    \end{pmatrix},
    \end{equation}
where $\alpha =|\nabla \mathcal{E}|^2=\frac{4u^4}{(1+2\bar{\Phi} \Phi_1)^2}G\cdot G,\beta=\frac{4u^4}{|1+2\bar{\Phi} \Phi_1|^2}G\cdot\bar{G}$, $D=|\alpha|^2-\beta^2(<0)$.  From (\ref{5.2}) and (\ref{5.4}),  $\alpha,\beta$ are independent of $\varphi$.

 Combining (\ref{2.7}) with (\ref{2.4}), we have 
\begin{equation}\label{5.8}
    \triangle \Phi=2G\cdot \nabla\Phi,\ \triangle \mathcal{E}=2G\cdot \nabla\mathcal{E}.
\end{equation}
It follows from $d\Phi=\Phi_1 d\mathcal{E}$ that 
\begin{equation}
    \begin{split}
        \triangle \Phi&=\Phi_1\triangle \mathcal{E}+\alpha\Phi_{11}=2G\cdot \nabla\Phi+\alpha\Phi_{11}.
    \end{split}
\end{equation}
Since we assume $G\cdot G\neq 0$ at some point (otherwise, we are in the case treated in Section 4), $\Phi_{11}=0$ on  the  open set where $G\cdot G \neq 0$. Since $\Phi$ is analytic in $\mathcal{E}$ and independent of $\phi$,  we have  $\Phi_{11}\equiv 0$.   Combining this with $\Phi_{12}=\Phi_{13}=0$, we conclude that $\Phi_1$ is a constant. This implies  
\begin{equation} \label{5.10}
\Phi=\Phi_1 \cdot (\mathcal{E}+C_2),
\end{equation}
for some $C_2\in \mathbb{C}$.

Now we compute the components of the Simon tensor.

Set 
$
v=\epsilon_{123}\in i \mathbb{R},\  v^2=\frac{\rho^2}{D},
$
and 
\begin{equation}
    B_{ij}\triangleq \nabla_{(i}G_{j)}+\frac{1}{2}G_i(G_j+\bar{G}_j)+\frac{1}{2}G_j(G_i+\bar{G}_i)-\frac{1}{2}h_{ij}G^k(G_k+\bar{G}_k)+\frac{1}{2}\tilde{R}_{ij}.
\end{equation}
Then   $S_{ij}=\frac{1}{2}\epsilon_{ikl}G^k B_{j}{}^{l}+\frac{1}{2}\epsilon_{jkl}G^k B_{i}{}^{l}$.

Since  $\tilde{R}_{ij}=\eta\cdot\bar{\eta} h_{ij}-\eta_i\bar{\eta}_j-\eta_j\bar{\eta}_i$, by direct computation, we have 
\begin{equation}
\begin{split}
    B_{12}=&\frac{1}{2}(\nabla_1G_2+\nabla_2G_1)+\frac{1}{2}G_1\bar{G}_2-\frac{1}{2}h_{12}G^k(G_k+\bar{G}_k)+\frac{1}{2}\eta\cdot \bar{\eta}h_{12}-\frac{1}{2}\eta_1 \bar{\eta}_2\\    
    =&-\Gamma_{12}^1G_1+\frac{\beta}{2D}[G^k(G_k+\bar{G}_k)-\eta\cdot\bar{\eta}],
\end{split}
\end{equation}
where we have used the identity $\partial_2 G_1+G_1\bar{G}_2-\eta_1 \bar{\eta}_2=0$, which follows from (\ref{2.5}). 

Similarly, we have 
\begin{equation}
    \begin{split}
    B_{33}=&\nabla_3G_3-\frac{1}{2}h_{33}G^k(G_k+\bar{G}_k)+\frac{1}{2}\eta\cdot \bar{\eta}h_{33}\\    
    =&-\Gamma_{33}^1G_1-\frac{\rho^2}{2}[G^k(G_k+\bar{G}_k)-\eta\cdot\bar{\eta}],
\end{split}
\end{equation}
\begin{equation}
       \begin{split}
    B_{22}=&\nabla_2G_2-\frac{1}{2}h_{22}G^k(G_k+\bar{G}_k)+\frac{1}{2}\eta\cdot \bar{\eta}h_{22}\\    
    =&-\Gamma_{22}^1G_1-\frac{\alpha}{2D}[G^k(G_k+\bar{G}_k)-\eta\cdot\bar{\eta}].
\end{split} 
\end{equation}

Then 
\begin{equation}\label{5.15}
\begin{split}
    S_{13}&=\frac{G_1}{2}\epsilon_{1km}h^{1k}h^{mn}B_{3n}+\frac{G_1}{2}\epsilon_{3km}h^{1k}h^{mn}B_{1n}\\
    &=\frac{vG_1}{2}(\frac{\beta}{\rho^2}B_{33}+DB_{12})\\
    &=-\frac{vG_1^2}{2}(\frac{\beta}{\rho^2}\Gamma^1_{33}
                    +D\Gamma^1_{12}),
\end{split}
\end{equation}
and
\begin{equation}\label{5.16}
    S_{23}=\frac{vG_1}{2}(-\frac{\alpha}{\rho^2}B_{33}+DB_{22})=-\frac{vG_1^2}{2}(-\frac{\alpha}{\rho^2}\Gamma^1_{33}+D\Gamma^1_{22}).
\end{equation}

From (\ref{5.15}) and (\ref{5.16}), we have 
\begin{equation}
    \alpha S_{13}+\beta S_{23}  =-\frac{vDG_1^2}{2}(\alpha\Gamma^1_{12}+\beta\Gamma^1_{22})=0. 
\end{equation}
Note that we have  $0=\nabla_2 g^{11}=\partial_2 \alpha+\Gamma_{2k}^{1}g^{1k}$, which implies
\begin{equation}\label{5.18}
    \partial_2\alpha=-2(\alpha\Gamma^1_{12}+\beta\Gamma^1_{22})=0.
\end{equation}
Thus $\alpha$ is a function of $\mathcal{E}$ alone. 

On the other hand, from (\ref{5.7}), the following  connection coefficients can be computed: 
\begin{equation}
    \begin{split}
        \Gamma_{33}^1=&-\alpha\rho\partial_1\rho-\beta\rho\partial_2\rho,\\
        \Gamma_{12}^1=&\frac{\alpha}{2}\partial_2(\frac{\bar{\alpha}}{D})+\frac{\beta}{2}\partial_1(\frac{\alpha}{D}),\\
        \Gamma_{22}^1=&-\alpha\partial_2(\frac{\beta}{D})-\frac{\alpha}{2}\partial_1(\frac{\alpha}{D})+\frac{\beta}{2}\partial_2(\frac{\alpha}{D}).
    \end{split}
\end{equation}

Then  $S_{23}=0$ is equivalent to  
\begin{equation}\label{5.20}
\begin{split}
        &(\alpha\partial_1+\beta\partial_2)\log\rho-D\partial_2(\frac{\beta}{D})-\frac{D}{2}\partial_1(\frac{\alpha}{D})-\frac{\beta}{2D}\partial_2D\\
        &=(\alpha\partial_1+\beta\partial_2)\log\rho-\frac{1}{2}\partial_1\alpha-\partial_2\beta+\frac{1}{2} (\alpha\partial_1+\beta\partial_2)\log (-D)=0.
\end{split}
\end{equation}

It follows from  (\ref{5.8}) that 
\begin{equation} \label{5.21}
\begin{split}
2\alpha G_1=\triangle\mathcal E&=\frac{1}{\sqrt{\det h}}\partial_i(\sqrt{\det h}h^{ij}\partial_j\mathcal{E})\\
&=\frac{\sqrt{-D}}{\rho}[\partial_1\left(\frac{\alpha\rho}{\sqrt{-D}}\right)+\partial_2\left(\frac{\beta\rho}{\sqrt{-D}}\right)]\\
&=(\alpha\partial_1+\beta\partial_2)\log\frac{\rho}{\sqrt{-D}}+\alpha_1+\beta_2.
\end{split}
   \end{equation}
Adding  (\ref{5.21}) to  (\ref{5.20}) yields 
\begin{equation}\label{5.22}
    2(\alpha\partial_1+\beta\partial_2)\log\rho+\frac{1}{2}\partial_1\alpha-2\alpha G_1=0.
\end{equation}

Subtracting (\ref{5.21}) from (\ref{5.20}) yields 
\begin{equation}\label{5.23}
    \begin{split}
(|\alpha|^2-3\beta^2)\alpha_1-2\alpha\beta\bar{\alpha}_2+4\alpha(\beta\beta_1+\bar{\alpha}\beta_2)-4D\alpha G_1&=0,\\
(|\alpha|^2-3\beta^2)\bar{\alpha}_2-2\bar{\alpha}\beta\alpha_1+4\bar{\alpha}(\beta\beta_2+\alpha\beta_1)-4D\bar{\alpha}\bar G_2&=0.
    \end{split}
\end{equation}

Multiplying the first equation in  (\ref{5.23}) by $\beta$ and subtracting the second equation multiplied by $\alpha$ yields:  
\begin{equation}\label{5.24}
\begin{split}
    3\beta\alpha_1-\alpha\bar{\alpha}_2-4\alpha\beta_1-4\alpha\beta G_1+4|\alpha|^2 \bar{G}_2&=0,\\
     3\beta\bar{\alpha}_2-\bar{\alpha}{\alpha}_1-4\bar{\alpha}\beta_2-4\bar{\alpha}\beta \bar{G}_2+4|\alpha|^2 {G}_1&=0.   \end{split}
 \end{equation}

Multiplying  the equation in  (\ref{5.22}) by $\bar{\alpha}$ and subtracting $\beta$ times the conjugate of (\ref{5.22})  yields: 
\begin{equation} \label{5.25}
2 D\partial_1(\log \rho)+\frac{1}{2} \bar{\alpha}\alpha_1-\frac{1}{2}\beta \bar{\alpha}_2-2|\alpha|^2 G_1+2\bar{\alpha}\beta \bar{G}_2=0.
\end{equation}

Subtracting the first equation in (\ref{5.24}) multiplied by $\frac{\beta}{2\alpha}$  from (\ref{5.25}), we obtain 

\begin{equation}\label{5.26}
    D\frac{\rho_1}{\rho}=-\frac{1}{4}\bar{\alpha}\alpha_1+\frac{3\beta^2}{4\alpha}\alpha_1-\beta\beta_1+DG_1.
\end{equation}
In view of  $(\bar{\alpha})_1=0$ and $G_1=(\log u^2)_1$,    (\ref{5.26}) becomes 
\begin{equation} \label{5.27}
    \partial_1(\frac{\rho\alpha^{\frac{3}{4}}}{u^2\sqrt{-D}})=0.
\end{equation}
 From   $\partial_2\alpha=0$ and (\ref{5.27}), we have 
\begin{equation}
    \partial_1(\frac{\rho|\alpha|^{\frac{3}{2}}}{u^2\sqrt{-D}})=0 =\partial_2(\frac{\rho|\alpha|^{\frac{3}{2}}}{u^2\sqrt{-D}}).
\end{equation}
Therefore, 
\begin{equation}
    \frac{\rho|\alpha|^{\frac{3}{2}}}{u^2\sqrt{-D}}=f_0(\varphi),
\end{equation}
where $f_0$ is a real-valued function. After a reparameterization of  $\phi$, we can arrange for $f_{0}(\phi)$ to be identically $1$:

\begin{equation} \label{5.30}
     \frac{\rho |\alpha|^{\frac{3}{2}}}{u^2\sqrt{-D}}=1.
\end{equation}

Equation (\ref{5.30}) shows that $\rho$ can be expressed in terms of $\alpha, \beta, u$. In particular, $\rho$ is independent of $\phi$.

\section{Solving the Einstein equations}
In this section, we completely determine all the metric coefficients in the case in which   $G\neq 0$, $G\times \bar{G} \neq 0$  hold everywhere and $G\cdot G \not \equiv 0$.

It turns out that we need only solve for  the four functions  $\alpha, \beta, \rho, u^2$ and the 1-form $ \omega$. Although the derivation is analogous to that in \cite{P70}, we present the detailed computations here for completeness.

Differentiating the first equation in  (\ref{5.24})  with respect to $x^2$ and dividing the result by $-\alpha$, we have  
\begin{equation} \label{6.1}
    \begin{split}
        \bar{\alpha}_{22}=&-4\beta_{12}+3\frac{\alpha_1\beta_2}{\alpha}-4\beta_2G_1+4\bar{\alpha}_2\bar{G}_2+4\beta(G_1
    \bar{G}_2-\frac{|\Phi_1|^2}{u^2})-4\bar{\alpha} \bar{G}_2^2,\\
        \alpha_{11}=&-4\beta_{12}+3\frac{\bar{\alpha}_2\beta_1}{\bar{\alpha}}-4\beta_1\bar{G}_2+4\alpha_1G_1+4\beta(G_1
    \bar{G}_2-\frac{|\Phi_1|^2}{u^2})-4\alpha G_1^2.
    \end{split}
\end{equation}
The latter equation is obtained by conjugation. 
Hence 
\begin{equation}\label{6.2}
\begin{split}
    \alpha_{11}-\bar{\alpha}_{22}=&3\frac{\bar{\alpha}_2\beta_1}{\bar{\alpha}}-3\frac{\alpha_1\beta_2}{\alpha}+4\alpha_1G_1-4\bar{\alpha}_2\bar{G}_2\\
    &-4\beta_1\bar{G}_2+4\beta_2G_1-4\alpha G_1^2+4\bar{\alpha}\bar{G}_2^2.    
\end{split}
\end{equation}
Solving the equations in (\ref{5.24}) for $\beta_1$ and $\beta_2$, respectively, and substituting the results into (\ref{6.2}), we have
\begin{equation}\label{6.3}
\begin{split}
   \alpha_{11}-\frac{3\alpha_1^2}{4\alpha}=\bar{\alpha}_{22}-\frac{3\bar{\alpha}_2^2}{4\bar{\alpha}}.
\end{split}
\end{equation}

Taking the derivative of (\ref{6.3}) with respect to $x^1$, we find that the quantity  $\alpha_{11}-\frac{3\alpha_1^2}{4\alpha}$ is a real constant. 
We now prove that this constant is zero.

Recall the Bochner formula:
$$
\triangle |\nabla \phi|^2=2|\nabla^2 \phi|^2+2\langle \nabla \phi, \nabla \triangle \phi  \rangle+2 Ric(\nabla \phi, \nabla \phi),
$$
where $|\nabla \phi|^2=\rho^{-2}$.  One can  compute the components of the Ricci curvature:
\begin{equation}
    R_{ij}=\begin{pmatrix}
        0 &G_1\bar G_2-\frac{|\Phi_1|^2}{u^2} &0\\
        G_1\bar G_2-\frac{|\Phi_1|^2}{u^2} & 0&0\\
        0&0&0
    \end{pmatrix}.
\end{equation}
In particular, $Ric(\nabla \phi, \nabla \phi)=0$. Since $\alpha, \beta, u^2, \rho$ are independent of $\phi$, we have $\langle \nabla \phi, \nabla \triangle \phi  \rangle=0$, and the Bochner formula reduces to 
$$
\triangle \rho^{-2}=2|\nabla^2 \phi|^2=4|\nabla \log \rho|^2 \rho^{-2},
$$
which is equivalent to 
\begin{equation}\label{6.5}
\begin{split}
  &\sqrt{-D}[\partial_1(\frac{(\alpha\partial_1+\beta\partial_2)\log\rho}{\sqrt{-D}})+\partial_2(\frac{(\beta\partial_1+\bar{\alpha}\partial_2)\log\rho}{\sqrt{-D}})]\\ 
    &+\alpha(\partial_1\log\rho)^2+2\beta(\partial_1\log\rho)(\partial_2\log\rho)+\bar{\alpha} (\partial_2\log\rho)^2=0.
\end{split}
   \end{equation}
Substituting (\ref{5.22}) into (\ref{6.5}),  we have 
\begin{equation}\label{6.6}
\begin{split}
    &\frac{1}{4}(\alpha_{11}+\bar{\alpha}_{22})-\alpha_1G_1-\bar{\alpha}_2\bar{G}_2+\alpha G_1^2+\bar{\alpha}\bar{G}_2^2\\
    &=(\frac{\alpha_1}{4}-\alpha G_1)(\frac{D_1}{2D}-\frac{\rho_1}{\rho})+(\frac{\bar{\alpha}_2}{4}-\bar{\alpha} \bar{G}_2)(\frac{D_2}{2D}-\frac{\rho_2}{\rho})\\
    &=(\frac{\alpha_1}{4}-\alpha G_1)(\log (\sqrt{-D}\rho^{-1}))_1+(\frac{\bar{\alpha}_2}{4}-\bar{\alpha} \bar{G}_2)(\log (\sqrt{-D}\rho^{-1}))_2    
    \end{split}
\end{equation}
where we have used $\alpha (\log \rho)_1+\beta (\log \rho)_2=\alpha G_1-\frac{\alpha_1}{4}$, which follows from (\ref{5.25}) and its conjugate.  Note that (\ref{5.30}) implies 
$$
(\log (\sqrt{-D}\rho^{-1}))_1=(\log (|\alpha|^{\frac{3}{2}} u^{-2}))_1=\frac{3\alpha_1}{4\alpha}-G_1. 
$$
Substituting this identity into (\ref{6.6}) and simplifying, we obtain 
\begin{equation}\label{6.7}
\begin{split}
\alpha_{11}-\frac{3\alpha_1^2}{4\alpha}=-\bar{\alpha}_{22}+\frac{3\bar{\alpha}_2^2}{4\bar{\alpha}}.
\end{split}
\end{equation}
Comparing (\ref{6.3}) and (\ref{6.7}), we have \begin{equation}
    4\alpha\alpha_{11}-3\alpha_1^2=0,
\end{equation}
 which is  the same equation  as in the vacuum case (see \cite{P70}). 

Solving this equation gives two families of solutions:
\begin{equation}\label{6.9}
\begin{split}
&(\bm{\alpha I}).\     \alpha=\frac{1}{4c_1}(\mathcal{E}+c_2)^4,\\
&(\bm{\alpha II}). \ \ \alpha= \alpha_0, 
\end{split}
   \end{equation}
where $c_1,c_2,\alpha_0$ are constants. 

We  first consider Case $\bm{(\alpha I)}$.  By  replacing $\mathcal{E}$  with $\mathcal{E}+iIm(c_2)$, we may assume the constant $c_2$ in (\ref{6.9}) is real. 
We retain the same notation for the constants $c_0, c_1, c_2, C_2, \Phi_1$ in (\ref{5.6}), (\ref{5.10}) and (\ref{6.9}). 

We begin with $\alpha=\frac{1}{4c_1}(\mathcal{E}+c_2)^4$. To solve for $\beta$, we multiply the first equation of (\ref{5.24}) by $u^2|\alpha|^{-\frac{3}{2}}$ to obtain
\begin{equation}\label{6.10}
    4(u^2|\alpha|^{-\frac{3}{2}}\beta)_1+|\alpha|^{-\frac{3}{2}}(u^2\bar{\alpha}_2-4\bar{\alpha}\partial_2u^2)=0.
\end{equation}
Since $u^2=\frac{\mathcal{E}+\bar{\mathcal{E}}}{2}+\Phi\bar{\Phi}+c_0$, we have
\begin{equation} \label{6.11}
\begin{split}
    \partial_1[
\frac{u^2\beta}{(\mathcal E+c_2)^3(\bar{\mathcal E}+c_2)^3}]&=-\frac{1+2|\Phi_1|^2(\bar{C}_2-c_2)}{8\bar c_1(\mathcal E+c_2)^2}-\frac{\varepsilon}{4\bar{c}_1(\mathcal E+c_2)^3}\\&
=\partial_1[\frac{1+2|\Phi_1|^2(\bar{C}_2-c_2)}{8\bar c_1(\mathcal E+c_2)}+\frac{\varepsilon}{8\bar c_1(\mathcal E+c_2)^2}],
\end{split}
\end{equation}
where $\varepsilon=c_0-c_2+|\Phi_1|^2|C_2-c_2|^2\in\mathbb{R}$. Let 
\begin{equation} \nonumber 
\begin{split}
F=& \frac{u^2\beta}{(\mathcal E+c_2)^3(\bar{\mathcal E}+c_2)^3}
-\frac{1+2|\Phi_1|^2(\bar{C}_2-c_2)}{8\bar c_1(\mathcal E+c_2)}-\frac{\varepsilon}{8\bar c_1(\mathcal E+c_2)^2}\\& 
-\frac{1+2|\Phi_1|^2({C}_2-c_2)}{8 c_1(\overline{\mathcal E}+c_2)}-\frac{\varepsilon}{8  c_1(\overline{\mathcal E}+c_2)^2}.
\end{split}
\end{equation}
Then (\ref{6.11}) implies $\partial_1 F=0$ and $\partial_2F=0$, i.e.,  $F$ is constant.
Therefore 

\begin{equation} \label{6.12}
\begin{split}
\beta=\frac{(\mathcal E+c_2)^3(\bar{\mathcal E}+c_2)^3}{u^2}& [ 
\frac{1+2|\Phi_1|^2(\bar{C}_2-c_2)}{8\bar c_1(\mathcal E+c_2)}+\frac{\varepsilon}{8\bar c_1(\mathcal E+c_2)^2}\\& 
+\frac{1+2|\Phi_1|^2({C}_2-c_2)}{8 c_1(\overline{\mathcal E}+c_2)}+\frac{\varepsilon}{8  c_1(\overline{\mathcal E}+c_2)^2}+c_3],
\end{split}
\end{equation}
where $c_3\in \mathbb{R}$. Combining (\ref{5.6}), (\ref{6.9}), (\ref{6.12}), and (\ref{5.30}), 
we completely determine the horizontal metric $h$.

To determine the whole Lorentzian metric,  it remains to solve for  $\omega$. 

Since $d\omega={i}u^{-2} \ast_h(G-\bar{G})$, by direct computation, we have 
$$
d\omega=-u^{-2}\frac{\rho}{\sqrt{-D}}[(\bar{\alpha}\bar{G}_2-\beta G_1)d\mathcal{E}+ ({\alpha}{G}_1-\beta \bar{G}_2) d\bar{\mathcal{E}}].
$$
From the first equation of (\ref{5.24}), we have $\bar{\alpha}\bar{G}_2-\beta G_1= \beta_1+\frac{1}{4}\bar{\alpha}_2-\frac{3}{4} \beta \alpha_1 \alpha^{-1}$,  which, together with (\ref{5.30}) and (\ref{6.9}), implies 
\begin{equation}\label{6.13}
    \begin{split}
        d\omega&= -\frac{1}{|\alpha|^{\frac{3}{2}}}[(\beta_1-\frac{3\beta\alpha_1}{4\alpha}+\frac{1}{4}\bar{\alpha}_2)d\mathcal{E}\wedge d\varphi+(\beta_2-\frac{3\beta\bar{\alpha}_2}{4\bar{\alpha}}+\frac{1}{4}\alpha_1)d\bar{\mathcal{E}}\wedge d\varphi]\\
        &=d\{\frac{1}{|\alpha|^{\frac{3}{2}}}[-\beta+\frac{(\mathcal E+c_2)\bar{\alpha}_2+(\bar{\mathcal E}+ c_2)\alpha_1}{8}]\}\wedge d\varphi.
    \end{split}
\end{equation}
Hence 
\begin{equation} \label{6.14}
    \omega=
\frac{1}{|\alpha|^{3/2}}[-\beta+\frac{(\mathcal E+c_2)\bar{\alpha}_2+(\bar{\mathcal E}+c_2)\alpha_1}{8}]d\varphi+df
\end{equation}
for some real function $f$. 
As in  Sections 3 and 4,  we may assume $f=0$ in (\ref{6.14})  by  replacing  the time function $t$ with $t+f$. 

Now we show that the metric belongs to the class d) in Theorem \ref{t1.1}. Let $A= [1+2|\Phi_1|^2(C_2-c_2)]$. We define 
\begin{equation}\label{6.15}
\begin{split}
        &m+in\triangleq \bar{A}\sqrt{c_1}, r+iy=-\frac{2\sqrt{c_1}}{\mathcal{E}+c_2},Q^2=4|\Phi_1|^2|c_1|,\\
        &K=8c_3|c_1|^2-\frac{Q^2}{2},\ \Delta_r=\varepsilon r^2-2mr+K+Q^2,\ \Delta_y=-\varepsilon y^2+2ny+K.
\end{split}
\end{equation}

Since $|\mathcal{E}+C_2|^2=|C_2-c_2-\frac{2\sqrt{c_1}}{r+iy}|^2=|C_2-c_2|^2+\frac{4|c_1|}{r^2+y^2}-4Re((\bar{C}_2-c_2)\frac{\sqrt{c_1}}{r+iy})$, we have 
\begin{equation}\nonumber
    \begin{split}
        u^2=&\frac{\mathcal{E}+c_2}{2}+\frac{\bar{\mathcal{E}}+c_2}{2}+|\Phi|^2+c_0-c_2\\
        =&-2Re(\frac{\sqrt{c_1}}{r+iy})+|\Phi_1|^2|\mathcal{E}+C_2|^2+c_0-c_2\\
        =&-2Re(\frac{\sqrt{c_1}}{r+iy})-4Re(|\Phi_1|^2(\bar{C}_2-c_2)\frac{\sqrt{c_1}}{r+iy})+\frac{Q^2}{r^2+y^2}+ \varepsilon.
    \end{split}
\end{equation}

Combining the first two terms on the right-hand side yields the following simplified expression for $u^2$:
\begin{equation}
    \begin{split}
        u^2 =&-2Re(\frac{m+in}{r+iy})+\frac{Q^2}{r^2+y^2}+ \varepsilon\\
        =&\frac{\varepsilon(r^2+y^2)-2mr-2ny+Q^2}{r^2+y^2}=\frac{\Delta_r-\Delta_y}{r^2+y^2}.
    \end{split}
\end{equation}

From 
\begin{equation}
\begin{split}
    \frac{\beta}{|\alpha|^{\frac{3}{2}}}=&\frac{|c_1|^{\frac{3}{2}}}{u^2}\{2Re(\frac{\bar{A}(\mathcal{E}+c_2)+\varepsilon}{\bar{c}_1(\mathcal{E}+c_2)^2})+8c_3\}\\
    =&\frac{|c_1|^{\frac{3}{2}}}{u^2}\{-\frac{1}{|c_1|^2}Re[(m+in)(r+iy)-\frac{\varepsilon}{2}(r+iy)^2]+8c_3\}\\
    =&\frac{1}{2u^2|c_1|^{\frac{1}{2}}}\{\epsilon(r^2-y^2)-2mr+2ny+2K+Q^2\}\\
    =& \frac{(r^2+y^2)(\Delta_r+\Delta_y)}{2|c_1|^{\frac{1}{2}}(\Delta_r-\Delta_y)},
\end{split}
\end{equation}
and
\begin{equation}\nonumber
\begin{split}
    \frac{1}{8|\alpha|^{\frac{3}{2}}}((\mathcal E+c_2)\bar{\alpha}_2+(\bar{\mathcal E}+ c_2)\alpha_1)=&|c_1|^{\frac{3}{2}}[2Re(\frac{1}{\bar{c}_1(\mathcal{E}+c_2)^2})]=\frac{r^2-y^2}{2|c_1|^{\frac{1}{2}}}, 
\end{split}
\end{equation}
it follows that 
\begin{equation}
\begin{split}
    & \omega=\frac{1}{2|c_1|^{\frac{1}{2}}}[r^2-y^2-(r^2+y^2)\frac{\Delta_r+\Delta_y}{\Delta_r-\Delta_y}]d\varphi=-\frac{y^2\Delta_r+r^2\Delta_y}{|c_1|^{\frac{1}{2}}(\Delta_r-\Delta_y)}d\varphi.
\end{split}
\end{equation}

Substituting  $\alpha, \beta, \omega, u^2, \rho^2$ into  the expression for $\tilde{g}$: 
$$
\tilde{g}=-u^2(dt+\omega)^2+u^{-2}D^{-1}(\bar{\alpha} (d{\mathcal{E}})^2-2\beta d\mathcal{E} d\bar{\mathcal{E}}+\alpha( d\bar{\mathcal{E}})^2)+u^{-2} \rho^2 (d\varphi)^2,  
$$
and letting $d\phi=\frac{1}{\sqrt{|c_1|}}d\varphi$,  we obtain 
\begin{equation} \label{6.19}
\begin{split}
    \tilde{g}=&-\frac{\Delta_r-\Delta_y}{r^2+y^2}(dt-\frac{y^2\Delta_r+r^2\Delta_y}{\Delta_r-\Delta_y}d\phi)^2+(r^2+y^2)(\frac{dr^2}{\Delta_r}+\frac{dy^2}{\Delta_y})+\frac{(r^2+y^2)\Delta_r\Delta_y}{\Delta_r-\Delta_y}d\phi^2\\
    =&-\frac{\Delta_r}{r^2+y^2}(dt-y^2d\phi)^2+\frac{\Delta_y}{r^2+y^2}(dt+r^2d\phi)^2+(r^2+y^2)(\frac{dr^2}{\Delta_r}+\frac{dy^2}{\Delta_y}).
\end{split}
\end{equation}
This family of metrics consists of non-accelerating Carter-type electrovacuum spacetimes. 

When $\varepsilon>0$, we may change the coordinates 
\begin{equation}
  \tilde{r}=\varepsilon^{-\frac{1}{2}}r,\ \tilde{y}=\varepsilon^{-\frac{1}{2}}y,\ \tilde{t}=\varepsilon^{\frac{1}{2}}t,\ \tilde{\phi}=\varepsilon^{\frac{3}{2}}\phi,
\end{equation}
and define
\begin{equation}
\begin{split}
   &  \tilde{m}=\varepsilon^{-\frac{3}{2}}m,\ \tilde{n}=\varepsilon^{-\frac{3}{2}}n,\ \tilde{K}=\varepsilon^{-2}K,\ \tilde{Q}=\varepsilon^{-1}Q,\\
   & \triangle_{\tilde{r}}=\tilde{r}^2-2\tilde{m}\tilde{r}+\tilde{K}+\tilde{Q}^2, \ \triangle_{\tilde{y}}=-\tilde{y}^2+2\tilde{n}\tilde{y}+\tilde{K}.
    \end{split}
\end{equation}

Equation (\ref{6.19}) remains unchanged, with all quantities now carrying tildes. 
Since $X$ is timelike, we have $\triangle_{\tilde{r}}-\triangle_{\tilde{y}}>0$. Moreover, since the metric is Lorentzian, it follows from (\ref{6.19}) that $\triangle_{\tilde{y}}>0$. The maximum of $\triangle_{\tilde{y}}$ over all possible $\tilde{y}$ is $\tilde{K}+\tilde{n}^2>0$.

Let $a=\sqrt{\tilde{K}+\tilde{n}^2}$. Under the following coordinate transformation $(\tilde{t}, \tilde{r}, \tilde{y}, \tilde{\phi})\rightarrow (\tau, \tilde{r}, \theta, \psi)$: 
\begin{equation}\nonumber
\tilde{t}=\tau -\frac{a^2+\tilde{n}^2}{a}\psi, \ \ \tilde{r}=\tilde{r}, \ \  \tilde{y}=n+a\cos\theta,\ \ \tilde{\phi}=-\frac{\psi}{a},
\end{equation} 
the Lorentzian metric $\tilde{g}$  takes the form
\begin{equation}
    \begin{split}
\tilde g=&-\frac{\Delta_{\tilde{r}}}{\tilde{r}^2+(\tilde{n}+a\cos\theta)^2}[d\tau
-(a\sin^2\theta-2\tilde{n}\cos\theta)d\psi]^2\\
&+\frac{\sin^2\theta}{\tilde{r}^2+(\tilde{n}+a\cos\theta)^2}[a d\tau-(\tilde{r}^2+a^2+\tilde{n}^2)d\psi]^2\\
&+\frac{\tilde{r}^2+(\tilde{n}+a\cos\theta)^2}{\Delta_{\tilde{r}}}d\tilde{r}^2+[\tilde{r}^2+(\tilde{n}+a\cos\theta)^2]d\theta^2,
\end{split}
\end{equation}
which  is the Kerr--Newman--NUT metric.

We now consider the  second case $\bm{(\alpha II)}$.

The calculation is similar to that in Case $(\bm{\alpha}I)$.   Let
 \begin{equation}
     r+iy=\frac{\mathcal{E}}{\sqrt{\alpha_0}}.
 \end{equation}
Then 
\begin{equation}
|\nabla r|^2-|\nabla y|^2=Re(\frac{\alpha}{\alpha_0})=1,\ \nabla r\cdot \nabla y=Im(\frac{\alpha}{\alpha_0})=0.
\end{equation}
Equation (\ref{5.10}) yields $\Phi=\Phi_1(\sqrt{\alpha_0}(r+iy)+C_2)$, 
\begin{equation}
    u^2=|\Phi_1(\sqrt{\alpha_0}(r+iy)+C_2)|^2+Re(\sqrt{\alpha_0}(r+iy))+c_0.
\end{equation}
To solve for $\beta$, we use (\ref{6.10}) to obtain 
\begin{equation}
    \partial_1(u^2\beta)=\bar{\alpha}\partial_2u^2=\bar{\alpha}_0(|\Phi_1|^2\mathcal{E}+\frac{1}{2}+|\Phi_1|^2C_2),
\end{equation}
hence
\begin{equation}
    u^2\beta=\frac{|\Phi_1|^2}{2}(\bar{\alpha}_0\mathcal{E}^2+\alpha_0\bar{\mathcal{E}}^2)+\bar{\alpha}_0(\frac{1}{2}+|\Phi_1|^2C_2)\mathcal{E}+\alpha_0(\frac{1}{2}+|\Phi_1|^2\bar{C}_2)\bar{\mathcal{E}}+c_3,
\end{equation}
for some $c_3\in \mathbb{R}$.

Similarly, from (\ref{6.13}), we have 
\begin{equation}
    d\omega=-\frac{d\beta\wedge d\varphi}{|\alpha_0|^{\frac{3}{2}}},\  \omega=-\frac{\beta}{|\alpha_0|^{\frac{3}{2}}}+f.
\end{equation}
Define 
\begin{equation}
    Q^2=|\alpha_0||\Phi_1|^2,\ m+in=\sqrt{\alpha_0}(1+2|\Phi_1|^2\bar{C}_2),\ \varepsilon=|\Phi_1|^2|C_2|^2+c_0,\ K=\frac{c_3}{|\alpha_0|}.
\end{equation}
Then
\begin{equation}
    u^2=Q^2(r^2+y^2)+mr-ny+\varepsilon,
\end{equation}
and 
\begin{equation}
    \begin{split}
        u^2\beta&=|\Phi_1|^2Re(\bar{\alpha}_0\mathcal{E}^2)+Re(\bar{\alpha}_0(1+2|\Phi_1|^2C_2)\mathcal{E})+c_3\\
                &=|\alpha_0|^2|\Phi_1|^2Re[(r+iy)^2]+Re(|\alpha_0|(m-in)(r+iy))+c_3\\
                &=|\alpha_0|(Q^2(r^2-y^2)+mr+ny+K).
    \end{split}
\end{equation}
Setting $f=0$ and defining $\Delta_r$ and $\Delta_y$ by
\begin{equation}
    \Delta_r=Q^2r^2+mr+\frac{K+\varepsilon}{2},\ \Delta_y=-Q^2y^2+ny+\frac{K-\varepsilon}{2},
\end{equation}
we obtain
\begin{equation}\label{6.33}
    \tilde{g}=-\Delta_r(dt-\frac{1}{|\alpha_0|^{\frac{1}{2}}}d\varphi)^2+\frac{dr^2}{\Delta_r}+\frac{dy^2}{\Delta_y}+\Delta_y(dt+\frac{1}{|\alpha_0|^{\frac{1}{2}}}d\varphi)^2.
\end{equation}
Define $\tilde{t}=t-\frac{1}{|\alpha_0|^{\frac{1}{2}}}\varphi,\  \tilde{\varphi}=t+\frac{1}{|\alpha_0|^{\frac{1}{2}}}\varphi$. Then we have 
\begin{equation}
 \tilde{g}=-\Delta_rd\tilde{t}^2+\frac{dr^2}{\Delta_r}+\frac{dy^2}{\Delta_y}+\Delta_yd\tilde{\varphi}^2,
\end{equation}
which is a direct product of two metrics $-\Delta_rd\tilde{t}^2+\frac{dr^2}{\Delta_r}$ and $\frac{dy^2}{\Delta_y}+\Delta_yd\tilde{\varphi}^2$, with constant Gaussian curvatures $-Q^2$ and $Q^2$, respectively. If $Q=0$, the metric $\tilde{g}$ is flat. If $Q\neq 0$,    the spacetime is locally isometric  to the Bertotti–Robinson spacetime.

\section{Proof of Theorem \ref{t1.1}}

Since $X$ is a  timelike Killing field, we can equip $U$ with an analytic structure so that $\tilde{g}, X, \tilde{H}$ are analytic. 

Note that we can always  assume  the region $U$ is simply connected.    In particular, there exist complex functions $\Phi$ and $\mathcal{E}$ satisfying $u\eta=d\Phi$ and  $d\mathcal{E}=2u^2G-2\bar{\Phi}d\Phi$. Then $\alpha=\langle \nabla \mathcal{E},  \nabla \mathcal{E} \rangle$, $\beta=\langle \nabla \mathcal{E},  \nabla \bar{\mathcal{E}} \rangle$ and $D=|\alpha|^2-\beta^2$ can be defined on all of $U$.  We remark that $u, G, \eta, \Phi, \mathcal{E}$ are also analytic in the analytic structure introduced above.

\begin{proof}[Proof of \textbf{Theorem \ref{t1.1}}]

The proof is divided into two parts. In the first part, we treat  the case in which $G\neq 0$ holds everywhere. In the second part, we deal with the case in which $G$ has some zeros.

\textbf{Part I: $G$ has no zeros}. 

 Since the characteristic method in Sections 5 and 6 may fail at points where $\alpha=0$ or $D=0$, we divide our argument into four cases:

\textbf{(I)} $\alpha\equiv 0$, $D\not \equiv 0$. 

In this case, $d\mathcal{E}\neq0$ on an open set $V$, and hence $1+2\Phi_1\bar{\Phi}\neq 0$ on $V$. Since $\alpha=0$, we have  $G\cdot G=0$ on $V$.  Since $G\cdot G$ is analytic on $U$,  it follows that  $G\cdot G=0$ on $U$,  i.e., $\tilde{g}$ is a null solution on $U$, which has been treated in Section 4.  

\textbf{(II)}  $D\equiv 0$, $\alpha \not \equiv 0$. 

As in Case (I), there exists an open set $V$ on which   $d\mathcal{E}\neq 0$ and $|G\times \bar{G}|_h^2=\frac{|1+2\Phi_1\bar{\Phi}|^4}{16u^8}|d\mathcal{E}\times d\bar{\mathcal{E}}|_h^2=-\frac{|1+2\Phi_1\bar{\Phi}|^4}{16u^8}D=0$.  We have $G\times \bar{G} \equiv 0$ on $U$, and $\tilde{g}$ is a degenerate solution, which has been handled  in Section 3.

\textbf{(III)}   $\alpha\equiv0$, $D\equiv 0$. 

In this case, $d\mathcal{E}=0$ and $\bar{\Phi}d\Phi\neq0$. Consider the potential transformation 
\begin{equation}\label{7.1}
\tilde\Phi=\Phi-c,\ \tilde{\mathcal {E}}=\mathcal E+2\bar c\Phi-|c|^2,\ 0\neq c\in \mathbb{C}.
\end{equation}
Then $d\tilde{\mathcal{E}}=2u^2G-2\bar{\tilde{\Phi}}d\tilde{\Phi}$, and 
\begin{equation}
d\tilde{\mathcal E}=2\bar cd\Phi\neq0,\ \tilde\beta=4|c|^2h^{-1}(d\Phi,d\bar\Phi)>0.    
\end{equation}

This reduces the present case to Cases \textbf{(I)}, \textbf{(II)} or \textbf{(IV)}.

\textbf{(IV)}  $\alpha\not \equiv 0, D\not \equiv 0$.

For any connected open set $V\subset U$ containing  no  zeros  of $\alpha$ or  $D$,   the results of Sections 5 and 6 show that  $h$ can be determined and one of the alternatives in (\ref{6.9}) holds on $V$. By analyticity, one of the alternatives in (\ref{6.9}) holds throughout $U$. Since $\alpha\neq 0$ in  $(\alpha II)$, we first consider  Case $(\alpha I)$.

\textbf{Case $(\alpha I)$}. 
Suppose that there exists a point $P$ such that $\alpha(P)=0$. Then $\mathcal{E}(P)+c_2=0$.  Let $\gamma(s):[0, b]\rightarrow U$ be an arbitrary  $h$-geodesic with $\gamma(0)=P$. Along $\gamma$, from (\ref{6.12}), we have 
\begin{equation}
    |\beta|=|dRe(\mathcal{E})|_h^2+|dIm(\mathcal{E})|_h^2\leq C|\mathcal{E}+c_2|^4, 
\end{equation}
and 
\begin{equation} \label{7.4}
\begin{split}
    \frac{d}{ds}|\mathcal{E}(\gamma(s))+c_2|^2\leq& C |\mathcal{E}(\gamma(s))+c_2|(|dRe(\mathcal{E})|_h+|dIm(\mathcal{E})|_h)\\
    \leq & C|\mathcal{E}(\gamma(s))+c_2|^3.
\end{split}
\end{equation}
Integrating (\ref{7.4}) gives  $|\mathcal{E}+c_2|^2= 0$ on $\gamma$, i.e., $\alpha=0$ on $\gamma$. Since $\alpha$ is invariant under $X$, it follows that $\alpha$ vanishes  in a neighborhood of $P$. By analyticity, $\alpha\equiv 0$ on $U$,  which yields a contradiction. We have  proved  that $\alpha\neq 0$ everywhere on $U$. 

 Since $\alpha$ has no zeros,  it follows that  $d\mathcal{E}\neq 0$ everywhere.   From $\alpha=\frac{4u^4}{(1+2\bar{\Phi} \Phi_1)^2}G\cdot G$, it follows that $1+2\Phi_1\bar{\Phi}\neq 0$ and  $G\cdot G\neq0$ hold everywhere. 
Since $\mathcal{E}+c_2\neq 0$,  we may introduce the variable  $r+iy=-\frac{2\sqrt{c_1}}{\mathcal{E}+c_2}$ and other  quantities   in  (\ref{6.15}). 

The results of Sections 5 and 6 imply that (\ref{6.19}) holds on the open set where $D\neq 0$.  If $D$ has no zeros,   this case  has been treated in Sections 5 and 6.

Now we assume there exists a point $P\in U$ with $D(P)=0$. 

We have the following formulas:  
\begin{equation}\label{7.5}
    |\nabla r|^2=\frac{\Delta_r}{u^2(r^2+y^2)},\ |\nabla y|^2=\frac{\Delta_y}{u^2(r^2+y^2)},\ h(\nabla r,\nabla y)=0,
\end{equation}
which initially hold  on the open set where $D\neq 0$ and extend to all of $U$ by analyticity. 
Since $D=-\frac{64|c_1|^2\Delta_r\Delta_y}{(\Delta_r-\Delta_y)^2(r^2+y^2)^4}, \ \Delta_r>\Delta_y\geq 0$, $D=0$ is equivalent to $\Delta_y=0$. 

The right-hand side of  (\ref{6.19}) is singular when $\Delta_{y}=0$. These singularities are caused by the choice of the coordinates.     We now show  that the singularities can be removed by a suitable coordinate transformation.

\textbf{Claim}.  $y_0=y(P)$ is a  simple root of $\Delta_y$.

Otherwise, from (\ref{7.5}),  we have 
\begin{equation}\label{7.6}
    |\nabla y|^2\leq C|y-y_0|^2,
\end{equation}
in a small neighborhood of $P$. Integrating (\ref{7.6}) yields $y\equiv y_0$ in a  neighborhood of $P$.  This implies that  $D\equiv0$ on $U$,  which is a contradiction.

Let  $k\triangleq \Delta_y'(y_0)\neq 0$. In a small neighborhood $B$ of $P$, consider  the transformation  $(t,r,y,\phi)\rightarrow (\bar{t}, r, R, \psi)$ defined by:  
\begin{equation}
\bar{t}=t-y_0^2\phi,  \frac{k}{4}R^2=y-y_0,  \psi=\frac{k}{2}\phi.
\end{equation}
Then
\begin{equation}\label{7.8}
\begin{split}
    \Delta_y=&\Delta_y-\Delta_{y_0}=-\varepsilon(y^2-y_0^2)+2n(y-y_0)\\
    =&-\varepsilon(y-y_0)^2+(-2\varepsilon y_0+2n)(y-y_0)=\frac{k^2R^2}{4}(1-\frac{\varepsilon R^2}{4}),
\end{split}
\end{equation}
\begin{equation}\label{7.9}
    \begin{split}
        dt-y^2d\phi &=d\bar{t}-(y^2-y_0^2)d\phi=d\bar{t}-\frac{y+y_0}{2}R^2d\psi\\
         \end{split}
\end{equation}
\begin{equation}\label{7.10}
    dt+r^2d\phi=d\bar{t}+\frac{2(r^2+y_0^2)}{k}d\psi,    dy=\frac{k}{2}RdR.
\end{equation}
Combining (\ref{6.19}), (\ref{7.8}), (\ref{7.9}) and (\ref{7.10}), we obtain 
\begin{equation}\label{7.11}
    \begin{split}
        \tilde{g}=&-\frac{\Delta_r}{r^2+y^2}(d\bar{t}-\frac{y+y_0}{2}R^2d\psi)^2+\frac{k^2R^2}{4(r^2+y^2)}(1-\frac{\varepsilon R^2}{4})(d\bar{t}^2+\frac{4(r^2+y_0^2)}{k}d\bar{t}d\psi)\\
        &+\frac{r^2+y^2}{\Delta_r}dr^2+\frac{(r^2+y_0^2)^2}{(r^2+y^2)}(1-\frac{\varepsilon R^2}{4})(dR^2+R^2d\psi^2)\\
        &+[\frac{r^2+y^2}{1-\varepsilon R^2/4}-\frac{(r^2+y_0^2)^2}{(r^2+y^2)}(1-\frac{\varepsilon R^2}{4})]dR^2.
        \end{split}
\end{equation}

Let 
\begin{equation}
    z^1=R\cos\psi,\ z^2=R\sin\psi.
\end{equation}
Then 
\begin{equation}\label{7.13}
\begin{split}
    &R^2d\psi=-z^2dz^1+z^1dz^2, RdR=z^1dz^1+z^2dz^2,\\
    &dR^2+R^2d\psi^2=(dz^1)^2+(dz^2)^2,
\end{split}
\end{equation}
and
\begin{equation} \label{7.14}
\begin{split}
r^2+y^2-(r^2+y_0^2)(1-\frac{\varepsilon R^2}{4})=&r^2+(y_0+\frac{kR^2}{4})^2-r^2-y_0^2+\frac{\varepsilon R^2(r^2+y_0^2)}{4}\\
=&R^2(\frac{ky_0}{2}+\frac{\varepsilon(r^2+y_0^2)}{4}+\frac{k^2R^2}{16}).
\end{split}
\end{equation}
Substituting (\ref{7.13}) and (\ref{7.14}) into (\ref{7.11}), we obtain
\begin{equation} \label{7.15}
    \begin{split}
        \tilde{g}=& -\frac{\Delta_r}{r^2+y^2}[d\bar{t}+\frac{y+y_0}{2}(z^2dz^1-z^1dz^2)]^2\\
        &+\frac{k^2R^2}{4(r^2+y^2)}(1-\frac{\varepsilon R^2}{4})d\bar{t}^2-\frac{k(r^2+y_0^2)}{r^2+y^2}(1-\frac{\varepsilon R^2}{4})d\bar{t}(z^2dz^1-z^1dz^2)\\
        &+\frac{r^2+y^2}{\Delta_r}dr^2+\frac{(r^2+y_0^2)^2}{(r^2+y^2)}(1-\frac{\varepsilon R^2}{4})[(dz^1)^2+(dz^2)^2]\\
        &+\frac{(\frac{ky_0}{2}+\frac{\varepsilon(r^2+y_0^2)}{4}+\frac{k^2R^2}{16})[r^2+y^2+(r^2+y_0^2)(1-\varepsilon R^2/4)]}{(r^2+y^2)(1-\varepsilon R^2/4)}(z^1dz^1+z^2dz^2)^2.
        \end{split}
\end{equation}
All the metric coefficients appearing in (\ref{7.15})  are analytic near the point $P$, and at  $P$,   we have 
\begin{equation}
    \tilde{g}=-\frac{\Delta_r}{r^2+y_0^2}d\bar{t}^2+\frac{r^2+y_0^2}{\Delta_r}dr^2+(r^2+y_0^2)[(dz^1)^2+(dz^2)^2],
\end{equation}
which  is a nondegenerate Lorentzian metric.  Note that  the rotational Killing field $\partial_{\psi}=-z^2\partial_{z^1}+z^1\partial_{z^2}$ vanishes at $P$. Therefore, $P$ lies on  the rotation axis of the non-accelerating Carter-type electrovacuum spacetime. 

Now we treat \textbf{Case $(\alpha II)$}.

Similarly, when $\alpha\equiv \alpha_0$, $\Delta_y(P)=0$ and $y_0$ is a simple root of $\Delta_y$. In a small neighborhood $B$ of $P$, consider the transformation $(t,r,y,\phi)\rightarrow (t, r, R, \psi)$ defined by:  
\begin{equation}
  \frac{k}{4}R^2=y-y_0,  \ \ \psi=\frac{|k|}{2}\phi.
\end{equation}
Then
\begin{equation}
    \Delta_y=\frac{k^2}{4}R^2(1-\frac{Q^2}{4}R^2)
\end{equation}
and 
\begin{equation}
    \tilde{g}=-\Delta_r dt^2+\frac{dr^2}{\Delta_r}+\frac{dR^2}{1-\frac{Q^2}{4}R^2}+R^2(1-\frac{Q^2}{4}R^2)d\psi^2.
\end{equation}
Let $z^1=R\cos\psi,\ z^2=R\sin\psi$.  Then 
    \begin{equation}\label{7.20}
    \begin{split}
         \tilde{g}=&-\Delta_r dt^2+\frac{dr^2}{\Delta_r}+\frac{(dz^1)^2+(dz^2)^2}{1-\frac{Q^2}{4}R^2}\\
         &+\frac{Q^2}{1-\frac{Q^2}{4}R^2}(\frac{Q^2R^2}{16}-\frac{1}{2})(z^1dz^2-z^2dz^1)^2,
    \end{split}
    \end{equation}
    which is regular at $R=0$. Equation (\ref{7.20}) is the  Bertotti–Robinson  metric,  and  $P$ lies on  the rotation axis of the Killing field $z^1\frac{\partial}{\partial z^2}-z^2\frac{\partial}{\partial z^1}$. 
    
    This completes the proof of \textbf{Part I}. 

\textbf{Part II:  $G$ has some zeros}. 

The zeros of $G$ can also be treated by distinguishing the following cases.

(\textbf{G0})\ $G\equiv 0$.

From (\ref{2.4}), $G\equiv 0$ yields $d\Phi\equiv 0$ on $U$. Thus, the spacetime is a vacuum spacetime with a parallel timelike vector field and is therefore flat.  

In the remaining cases, we assume $G\not\equiv 0$.

(\textbf{GI})\  $\alpha \equiv 0$ and $D\not\equiv 0$.  

As in (I), we have $G\cdot G\equiv 0$.  From (\ref{4.1}), $\kappa=\rho=\sigma=0 $ on the open set  $V$ where $G$ is non-vanishing. The same argument as in (\ref{4.2}) shows that $dr$ is a parallel  one-form on $V$. By analyticity, $dr$ can be extended uniquely to the  whole region $U$. We denote the resulting parallel one-form by $\gamma$. Since the domain $U$ is simply connected, there exists a globally defined function $\tilde{r}$ on $U$ such that $\gamma=d\tilde{r}$. We parametrize the level set of $\tilde{r}$ locally by a complex analytic  coordinate $w$  such that (\ref{4.8}) holds. On the overlap of two complex analytic  coordinates $w$ and $\tilde{w}$, we have $dwd\bar{w}=d\tilde{w}d\bar{\tilde{w}}$, which implies $\tilde{w}=e^{i\theta_0}w$. By replacing $\tilde{w}$ by $e^{-i\theta_0} \tilde{w}$,  one  can extend the complex analytic coordinate $w$ to a larger region. In this way, we find a globally defined complex function $w$ so that (\ref{4.8}) holds. Replacing $r$ by $\tilde{r}$ in   the  formulas  (\ref{4.9}) and (\ref{4.10}),  it follows that (\ref{4.10}) still holds, i.e., we still have  an electrovacuum pp-wave.   

(\textbf{GII})\  $\alpha \not\equiv 0$ and $D\equiv 0$.  

The same argument as in $(II)$ yields $G\times\bar{G}\equiv 0$. 

On the open set $V$ where  $G\neq 0$, by the argument in Section 3,  it follows that (\ref{3.24}) or (\ref{3.29}) holds. If there exists a point $P\in V$ such that $n=0 $ and $ y'(P)=0$, then integrating (\ref{3.17}) yields $y'\equiv 0$ on $V$. Since $|\nabla\Phi|^2=Q^2/y^4$ on $V$  , $|\nabla \Phi|^2$ is constant throughout $U$.   Consequently, according to Cases (DI) and (DII) in Section 3,  there exists $C_0\in\mathbb{C}$ such that
\begin{equation}
\begin{aligned}\Phi &=
\begin{cases}
        C_0-\frac{q_e-iq_m}{r+in},  & \text{Case (DI)},\\
        C_0+\frac{k(q_e-iq_m)}{Q^2}r,  & \text{Case (DII)},
\end{cases}
\end{aligned}
\end{equation}
which implies 
\begin{equation}\label{7.18}
\begin{aligned}
 |\nabla \Phi|^2&=
    \begin{cases}
    \frac{Q^2}{(r^2+n^2)^2}=\frac{1}{Q^2}|\Phi-C_0|^4, & \text{Case (DI)},\\
       \frac{k^2}{Q^2}|\nabla r|^2 =\frac{k^2}{Q^2},                                                 & \text{Case (DII)},
    \end{cases}
\end{aligned}
 \end{equation}
where $Q\neq 0$ on $V$. 

First,  we consider Case (DI). 

By analyticity, the identity $ |\nabla \Phi|^2=\frac{1}{Q^2}|\Phi-C_0|^4$ extends to $U$. If $d\Phi(P_0)=0$ at a point $P_0$, then integrating (\ref{7.18}) yields  $\Phi\equiv C_0$ and $d\Phi\equiv 0$. This reduces to the vacuum case. We now show that $G\neq 0$ everywhere in the degenerate vacuum case. The problem therefore reduces  to the case treated in Section 3.

Indeed, from (\ref{2.12}), one can prove 
\begin{equation}
(\Omega^4 |G|^2)^{\prime}=(\Omega^4 |G_0|^2)^{\prime}=0
\end{equation}
on $V$. Since $\Omega^2=kr^2-2mr-kn^2>0$ and  $u^2=\frac{\Omega^2}{r^2+n^2}$ hold on some open set  contained in $V$, there exists an open set $W\subset V$ such that $ \Omega^4 |G|^2=C_1>0$. Moreover,  direct computation on $W$ yields
\begin{equation}
\begin{split}
    |\nabla|G|^{-1}|^2&=\frac{(2kr-2m)^2}{C_1}=\frac{4k\Omega^2+4k^2n^2+4m^2}{C_1}\\
    &=\frac{4k}{\sqrt{C_1}|G|}+\frac{4k^2n^2+4m^2}{C_1},
\end{split}
\end{equation}
which is equivalent to 
\begin{equation}\label{7.21}
    (|\nabla |G|^2|^2-\frac{16k^2n^2+16m^2}{C_1}|G|^6)^2=\frac{256k^2}{C_1}|G|^{10}.
\end{equation}
By  analyticity, (\ref{7.21}) holds on all of $U$.  If $G(P_0)=0$ at some point $P_0$, integrating (\ref{7.21}) yields  $G\equiv 0$, which leads to a contradiction. 

Consequently, we may assume $d\Phi\neq 0$ and $\Phi\neq C_0$ everywhere. Since 
\begin{equation}
r=-Re(\frac{q_e-iq_m}{\Phi-C_0})
\end{equation}
is analytic on all of $U$ and  $|\nabla r|^2=1$  on $V$,  by analyticity, we have $|\nabla r|^2\equiv1$ on $U$.

Suppose that $G(P_0)=0$.  By extending the coordinates $\theta$ and $\phi$ constantly along the integral curves of $\nabla r$, we obtain regular coordinates near $P_0$.  The following identities
\begin{equation}\label{7.27}
\begin{split}
    &(\mathcal{L}_{\nabla r}h)_{ij}=2\nabla_{i}\nabla_jr=2\frac{\Omega'}{\Omega}(h_{ij}-\partial_ir\partial_jr),\\
    &\mathcal{L}_{\nabla r}[\frac{1}{\Omega^2}(h-dr^2)]=0,
\end{split}    
\end{equation}
still hold by analyticity.  The metric given by (\ref{3.27}) is regular at  $P_0$, since 
\begin{equation}
    y^2>0, \ \ \  \Omega^2=u^2y^2>0.
\end{equation}

We handle the remaining Case (DII). 

If $Q=0$, the vanishing of the curvature tensor ($\Psi_2=0$ in  Section 3) implies that the spacetime is locally isometric to Minkowski spacetime. We assume $Q\neq 0$ and hence $|\nabla \Phi|^2\neq0$ everywhere. Since
\begin{equation}
r=k^{-1}Re[(\Phi-C_0)(q_e+iq_m)]    
\end{equation}
is also analytic on all of $U$ and  $|\nabla r|^2=1$  on $V$,  by analyticity, we have $|\nabla r|^2\equiv1$ on $U$.  If $G(P_0)=0$, we can perform a  coordinate extension similar to that in Case (DI) and obtain (\ref{7.27}). The expression (\ref{3.32}) at  $P_0$ is also regular.

(\textbf{GIII})\  $\alpha \equiv 0$ and $D\equiv 0$.  
Applying the potential transformation (\ref{7.1}), this case reduces to $(GI),\ (GII)$ or $(GIV)$.

(\textbf{GIV})\  $\alpha \not\equiv 0$ and $D\not\equiv 0$.  

The same  calculation as in Case \textbf{(IV)} of \textbf{Part I}  shows that  $\alpha\neq 0$ everywhere on $U$, hence that  $d\mathcal{E}\neq 0$ everywhere on $U$. 
 Suppose $G(P_0)=0$ at some point $P_0$.  If $D(P_0)\neq0$,  the metric has an  analytic  expression   (\ref{6.19}) or (\ref{6.33}) in a neighborhood of $P_0$. If $D(P_0)=0$,  $P_0$ lies on the rotation axis of the non-accelerating Carter-type electrovacuum spacetime or the Bertotti–Robinson spacetime,  and the metric has an expression   (\ref{7.15}) or (\ref{7.20}) in a neighborhood of $P_0$.
\end{proof}

\noindent Bing-Long Chen $\&$ Ruo-Bin Wu\\
School of Mathematics,\\
Sun Yat-sen University, 510275,\\
Guangzhou, P.R. China, \\
 mcscbl@mail.sysu.edu.cn,  wurb7@mail2.sysu.edu.cn

\end{document}